\documentclass[twocolumn,twocolappendix]{aastex631}

\usepackage{graphicx}	
\usepackage{amsmath,bm,amssymb}	
\usepackage{multirow, threeparttable, booktabs, makecell}
\usepackage{hyperref}

\usepackage{color}

\newcommand{\fnl}{f_{\rm NL}^{\rm loc}}
\newcommand{\pgk}{P_{gk}}
\newcommand{\pgg}{P_{gg}}
\newcommand{\hpgk}{\hat{P}^{\ell=1}_{gk}}
\newcommand{\hpgg}{\hat{P}^{\ell=0,2,4}_{gg}}
\newcommand{\btau}{\bar{\tau}}

\begin{document}

\title[$\fnl$ from kSZ]{Constraint on primordial non-Gaussianity from the galaxy density--kSZ cross-power spectrum}

\correspondingauthor{Shaohong Li, Yi Zheng}
\email{lishh239@mail.sysu.edu.cn; zhengyi27@mail.sysu.edu.cn}

\author{Xichang Ouyang}
\affiliation{School of Physics and Astronomy, Sun Yat-Sen University, Zhuhai 519082, China}
\affiliation{CSST Science Center for the Guangdong–Hong Kong–Macau Greater Bay Area, SYSU, Zhuhai 519082, People’s Republic of China}

\author{Xunshuo Zhang}
\affiliation{School of Physics and Astronomy, Sun Yat-Sen University, Zhuhai 519082, China}
\affiliation{CSST Science Center for the Guangdong–Hong Kong–Macau Greater Bay Area, SYSU, Zhuhai 519082, People’s Republic of China}

\author{Shaohong Li}
\affiliation{School of Physics and Astronomy, Sun Yat-Sen University, Zhuhai 519082, China}
\affiliation{CSST Science Center for the Guangdong–Hong Kong–Macau Greater Bay Area, SYSU, Zhuhai 519082, People’s Republic of China}

\author{Yi Zheng}
\affiliation{School of Physics and Astronomy, Sun Yat-Sen University, Zhuhai 519082, China}
\affiliation{CSST Science Center for the Guangdong–Hong Kong–Macau Greater Bay Area, SYSU, Zhuhai 519082, People’s Republic of China}



\begin{abstract}
The kinetic Sunyaev--Zel'dovich (kSZ) effect probes the matter velocity field on large scales, which is an unbiased tracer of the matter density field according to the linear continuity equation. Cross-correlating the galaxy overdensity field with the kSZ signal therefore provides an effective measurement of the galaxy--matter cross-power spectrum. This measurement incorporates the scale-dependent ($\sim 1/k^2$) galaxy-bias signature induced by primordial non-Gaussianity. Here we present the first constraint on the local-type primordial non-Gaussianity parameter $\fnl$ from the galaxy density--kSZ cross-power spectrum: $\fnl=-177.80^{+332.38}_{-249.77}$, consistent with zero primordial non-Gaussianity. This work  provides an additional methodology for constraining inflationary physics using the kSZ effect.
\end{abstract}
\keywords{methods: data analysis, numerical --- cosmology: large-scale structure of Universe, theory}


\section{Introduction}
\label{sec:intro}
Unravelling the origin and evolution of the Universe remains one of the central goals of modern cosmology. Observations of the cosmic microwave background (CMB) have placed stringent constraints on the Gaussianity of the primordial density field~\citep{Ade2016}, but the exploration of primordial non-Gaussianity (PNG) is ongoing.

The local-type PNG parameterization can be written as~\citep{Komatsu2001}
\begin{equation}
    \Phi=\phi+\fnl\left(\phi^2-\left<\phi\right>\right),
    \label{eq:phi}
\end{equation}
where the total primordial gravitational potential $\Phi$ is decomposed into a linear Gaussian potential $\phi$ and a nonlinear, non-Gaussian contribution whose amplitude is parameterized by $\fnl$.

Canonical single-field inflation models generate $\fnl\sim\mathcal{O}(10^{-2})$~\citep{Maldacena2003}, and subsequent evolution can increase $\fnl$ to $\sim\mathcal{O}(1)$~\citep{Liguori2006,SmithK2011}. A detection of $\fnl\gtrsim1$ could therefore rule out slow-roll single-field inflation~\citep{Creminelli2004,Alvarez2014}, motivating a target precision of $\sigma(\fnl)\sim1$ for the future surveys. The current tightest PNG constraint is $\fnl=-0.9\pm5.1$ at 68\% confidence, obtained from the Planck bispectrum measurement~\citep{Planck2020PNG}. Although the CMB is a powerful probe, its information content on the largest scales is approaching the cosmic-variance limit, and order-unity improvements are consequently difficult to achieve with CMB data alone~\citep{Verde2000,Andrews2023}.

During structure formation, nonzero $\fnl$ induces a $\sim1/k^2$ scale-dependent galaxy bias on linear scales~\citep{Dalal2008}, providing an alternative route to PNG detection. Galaxy surveys including BOSS, eBOSS and DESI have used this signature in the galaxy power spectrum to constrain $\fnl$~\citep{Green2024,Cagliari2024,Chaussidon2025}. Reaching $\sigma(\fnl)\sim1$ with galaxy surveys remains difficult because of cosmic variance. Higher-order statistics, such as the bispectrum and three-point correlation function~\citep{Alvarez2014}, or multi-tracer analyses~\citep{Seljak2009,Sullivan2023}, can help overcome this limitation.

The peculiar velocity field probed by the kinetic Sunyaev--Zel'dovich (kSZ) effect serves as an unbiased tracer of the matter field at linear scales. Based on next-generation galaxy and CMB surveys, M\"unchmeyer et al. predict that combining kSZ tomography, for example through kSZ velocity reconstruction, with galaxy clustering can constrain $\fnl$ with a precision of $\sigma(\fnl)\sim0.5$~\citep{Munchmeyer2019}. Giri and Smith validated unbiased $\fnl$ recovery using kSZ simulations, with uncertainties consistent with Fisher forecasts~\citep{Giri2022}. Several subsequent studies have cross-correlated kSZ-reconstructed velocities with galaxy samples and obtained robust PNG constraints using observational data~\citep{Lague2025,Hotinli2025,Chaussidon2026,Hotinli2026}.

For kSZ velocity reconstruction, Giri and Smith further showed that the velocity-reconstruction bias $b_v^r$ becomes scale dependent at $k\gtrsim0.03$--$0.05\,h\,{\rm Mpc}^{-1}$, even when the true free-electron--galaxy density power spectrum is used in the optimal estimator~\citep{Giri2022}. This introduces an additional restriction on the $k$ modes available for PNG inference, alongside the usual restriction imposed by nonlinear galaxy bias.

Here we constrain PNG using an alternative kSZ observable. We directly cross-correlate the aperture-photometry-filtered CMB temperature field with the galaxy density field to measure the galaxy density--kSZ cross-power spectrum, $\pgk$, which acts as a proxy for the galaxy--matter density cross-power spectrum on linear scales. This approach does not require kSZ velocity reconstruction. We additionally test the scale dependence arising from the coupling between galaxy optical depth and momentum using the WebSky CMB simulation~\citep{Stein2020}. The effect is mild over the linear scales adopted here and does not bias our $\fnl$ constraint.

We present this work as a first trial to constrain $\fnl$ from the galaxy density-kSZ cross power spectrum. The used data and the $\pgk$ measurement is introduced in section~\ref{sec:pgk_data}. The $\pgk$ model is described in section~\ref{sec:pkg_model}. Results are presented in section~\ref{sec:result}, and conclusions and discussions are in section~\ref{sec:conclusion}.

\section{$\pgk$ measurement}
\label{sec:pgk_data}
\begin{figure}[t!]
\centering
\includegraphics[width=\columnwidth]{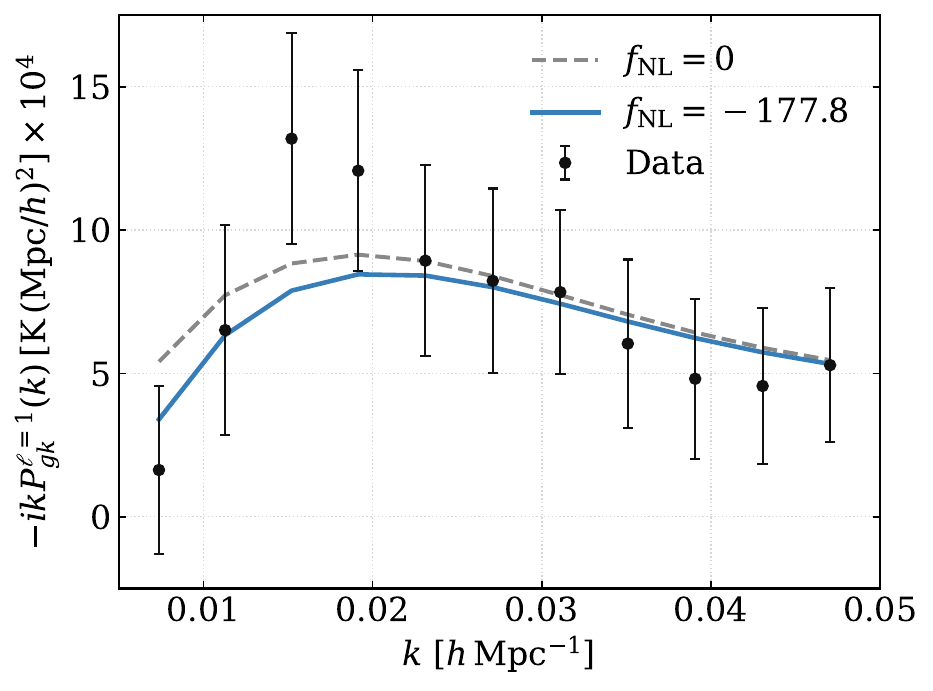}
\includegraphics[width=\columnwidth]{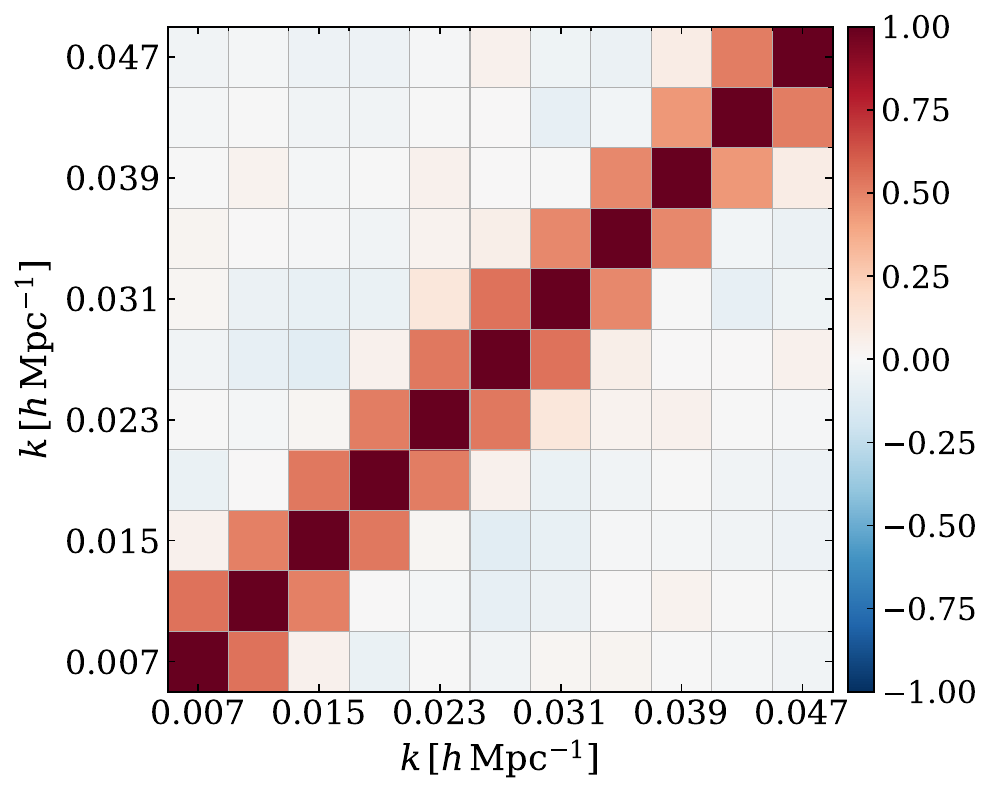}
\caption{\textbf{Measured galaxy density--kSZ cross-power spectrum.} Top: the measured kSZ dipole $\hpgk$ and the best-fitting theoretical model. Bottom: the corresponding correlation coefficient matrix.}
\label{fig:Pgk}
\end{figure}
We first infer the linear galaxy bias $b_1$ from the galaxy density power spectrum $\pgg$, fixing the cosmological parameters to the Planck 2018 results~\citep{PLANK2018} and marginalizing over nonlinear nuisance parameters. We then use $\pgk$ to constrain $\fnl$. The detailed data and methodology for the $\pgk$ and $\pgg$ measurements are presented in~\cite{LiSH2026}, where $\pgk$ and $\pgg$ were jointly analysed to improve cosmological parameter constraints. The same measurements are used in a companion study to infer halo gas density profiles and constrain baryonic feedback~\citep{LiSH2026b}~\footnote{The only difference in the present measurement is the use of a larger lattice box, with a box size of $5000\,h^{-1}{\rm Mpc}$ and $512^3$ grid cells, for the PNG analysis; boxes of the same size are applied to both the northern and southern Galactic caps.}.

The two power spectra are measured by cross-correlating either the galaxy density fluctuation $\delta n$ or the kSZ temperature field $\delta T$ with $\delta n$, using the Yamamoto estimator~\citep{Yamamoto05,Sugiyama2018}:
\begin{eqnarray}
    \hat{P}^{\ell}_{gg}(\boldsymbol{k})&=&\frac{2\ell+1}{A}\delta n_\ell(\boldsymbol{k})\delta n^*_\ell(\boldsymbol{k}),\\
    \hat{P}^{\ell}_{gk}(\boldsymbol{k})&=&-\frac{2\ell+1}{2A}\left[\delta T(\boldsymbol{k})\delta n^*_\ell(\boldsymbol{k})-\delta T^*(\boldsymbol{k})\delta n_\ell(\boldsymbol{k})\right],
    \label{eq:estimator}
\end{eqnarray}
where
\begin{eqnarray}
    \delta n_\ell(\boldsymbol{k})&=&\int d^3s\,e^{-i\boldsymbol{k}\cdot\boldsymbol{s}}\delta n(\boldsymbol{s})\mathcal{L}_\ell(\hat{\boldsymbol{k}}\cdot\hat{\boldsymbol{s}}),\label{eq:delta_n_l_k}\\
    \delta T(\boldsymbol{k})&=&\int d^3s\,e^{-i\boldsymbol{k}\cdot\boldsymbol{s}}\delta T(\boldsymbol{s}).\label{eq:delta_T_k}
\end{eqnarray}
The galaxy number-density fluctuation $\delta n(\boldsymbol{s})$ is constructed from the galaxy catalog and its corresponding random catalog as the Feldman--Kaiser--Peacock (FKP) field~\citep{Feldman1994}. The kSZ field consists of kSZ temperatures measured at galaxy positions using a compensated aperture-photometry filter of radius 2 arcmin, applied in spherical harmonic space to the CMB map~\citep{Chen2022,Li2024}.

The multipoles $\hat{P}^{\ell=0,2,4}_{gg}$ and $\hat{P}^{\ell=1}_{gk}$ are used in the analysis. Their covariance matrix is estimated with the delete-one jackknife method\citep{Sugiyama2018,Li2024}. We use \texttt{pypower}~\citep{Beutler2021} to calculate the survey window function from the random catalog and to account for the wide-angle effect.

The observational data comprise the Atacama Cosmology Telescope (ACT) Data Release 6 (DR6) map~\citep{Naess2025} and the CMASS galaxy sample\citep{Reid2016}. The WebSky CMB simulation~\citep{Stein2020} is used to quantify potential systematic effects in the analysis pipeline (appendix~\ref{app:tau_bias}).

\subsection{Atacama Cosmology Telescope map}
\label{subsec:ACT_map}

The kSZ signal is extracted from the arcminute-resolution CMB temperature map provided by the Atacama Cosmology Telescope (ACT) Data Release 6 (DR6)~\citep{Naess2025}\footnote{\href{https://lambda.gsfc.nasa.gov/product/act/act_dr6.02/act_dr6.02_maps_coadd_get.html}{act-planck\_dr4dr6\_coadd\_AA\_daynight\_f150\_map\_srcfree.fits}}. We utilize the combined day-night map at 150 GHz (f150), which is a coaddition of ACT DR4 and Planck data. This f150 map has an effective full width at half maximum (FWHM) of $1.42$ arcmin and a median noise level of $14\ \mu\text{K}\cdot\text{arcmin}$.  The mask map\footnote{\href{https://lambda.gsfc.nasa.gov/product/act/act_dr6.02/act_dr6.02_maps_ancillary_get.html}{srcsamp\_mask.fits}} is used to exclude point-source regions and galaxies located within masked high-contrast areas, thereby reducing foreground contamination~\citep{Naess2025}. Galaxies within approximately $3\sqrt{2}$ arcmin of the edges of either the CMB map or the mask are also removed to minimize edge artifacts. 

\subsection{CMASS}

The CMASS galaxy sample~\citep{Reid2016} is a principal spectroscopic sample from the final Data Release 12 (DR12) of the Baryon Oscillation Spectroscopic Survey (BOSS), part of the Sloan Digital Sky Survey III (SDSS-III). We select galaxies within the redshift range $0.43<z<0.75$~\footnote{From \href{https://data.sdss.org/sas/dr12/boss/lss/}{galaxy\_DR12v5\_CMASSLOWZTOT\_North/South.fits.gz} }. After masking, the overlap between the ACT footprint and the CMASS sample covers $4806\ \mathrm{deg}^2$, comprising $2916\,{\rm deg}^2$ in the Northern Galactic Cap and $1890\,{\rm deg}^2$ in the Southern Galactic Cap. The comoving sample volume is $2.3\ \mathrm{Gpc}^3/h^3$, and the galaxy number density is $1.9\times10^{-4}(h/\rm Mpc)^3$. Using the total weights ($w_{\mathrm{tot}}$) and the FKP weights ($w_{\mathrm{FKP}}$)~\citep{Feldman1994,Reid2016,Beutler2017}, the effective redshift of the galaxy sample is $z_{\mathrm{eff}} = 0.58$.

\section{$\pgk$ model}
\label{sec:pkg_model}

The primordial non-Gaussianity introduces an additional scale-dependent contribution to the galaxy bias~\citep{Dalal2008,Slosar2008}:
\begin{equation}
    b_g(k)=b_1+\fnl\frac{3H_0^2\Omega_{\rm m}\delta_c(b_g-1)}{k^2T(k)D(z)},
    \label{eq:bNL}
\end{equation}
where $b_1$ is the linear galaxy bias, $H_0$ is the Hubble constant, $\Omega_{\rm m}$ is the matter density parameter, $T(k)$ is the matter transfer function, $\delta_c=1.42$ is the critical overdensity corresponding to the effective Sheth--Tormen collapse threshold~\citep{Munchmeyer2019}, and $D(z)$ is the linear growth factor.

The kSZ temperature fluctuation probes the optical-depth-weighted galaxy momentum~\citep{kSZ1970,kSZ1972,kSZ1980}:
\begin{eqnarray}
    \frac{\Delta T_{\rm kSZ}}{T_{\rm CMB}}(\hat{\boldsymbol{n}})
    &=&-\int n_e(\hat{\boldsymbol{n}},l)\sigma_{\rm T}\frac{\boldsymbol{v}\cdot\hat{\boldsymbol{n}}}{c}\,dl\\
    &=&-\frac{\tau\boldsymbol{v}\cdot\hat{\boldsymbol{n}}}{c},
    \label{eq:delta_T}
\end{eqnarray}
where $n_e$ is the physical free-electron number density, $\boldsymbol{v}\cdot\hat{\boldsymbol{n}}$ is the electron peculiar velocity projected along the line of sight, and $\tau=\int\sigma_{\rm T}n_e\,dl$ is the galaxy optical depth.

Assuming that $\tau$ is independent of the galaxy density and velocity fields gives~\citep{Sugiyama2018,Li2024,LiSH2026}
\begin{equation}
    P_{gk}(k,\mu)\simeq\frac{T_{\rm CMB}\btau}{c}P_{gp}(k,\mu),
    \label{eq:Pgk}
\end{equation}
where $\btau$ is the mean optical depth of the galaxy sample and $P_{gp}$ is the galaxy density--momentum power spectrum. Although this assumption is commonly used in kSZ analyses, its violation could introduce a scale dependence that interferes with the PNG signature. We quantify this systematic uncertainty using WebSky in appendix~\ref{app:tau_bias} and find it to be subdominant over the linear $k$ range adopted in this work.

Because our $\fnl$ analysis is restricted to $k$ modes up to $k\sim0.05\,h\,{\rm Mpc}^{-1}$, linear theory is sufficient for $P_{gp}$~\citep{Sugiyama2018}:
\begin{equation}
    P_{gp}(k,\mu)=(b_g+b_vf\mu^2)\frac{i b_vf\mu aH}{k}P_{\rm lin}(k),
    \label{eq:Pgp}
\end{equation}
where $\mu$ is the cosine of the angle between the wavevector and the line of sight, $f$ is the linear growth rate, and $P_{\rm lin}(k)$ is the linear matter power spectrum. Using a nonlinear matter power spectrum instead produces a negligible difference. In this linear regime, the galaxy velocity field can be equated to the matter velocity field, so the galaxy velocity bias is $b_v=1$~\footnote{This $b_v$ should not be confused with the velocity-reconstruction bias $b_v^r$ discussed by Giri and Smith~\citep{Giri2022}.}~\citep{ZhengY2015,ChenJD2018}. 

Finally, we analyze the power spectrum multipoles in this work:
\begin{equation}
    P_{gk}^{\ell}(k)=\frac{2\ell+1}{2}\int_{-1}^{1}d\mu\,P_{gk}(k,\mu)\mathcal{L}_{\ell}(\mu).
    \label{eq:Pgk_l}
\end{equation}
 where $\mathcal{L}_{\ell}(\mu)$ is the Legendre polynomial of degree $\ell$.

\section{Results}
\label{sec:result}
\begin{figure}[t!]
\centering
\includegraphics[width=\columnwidth]{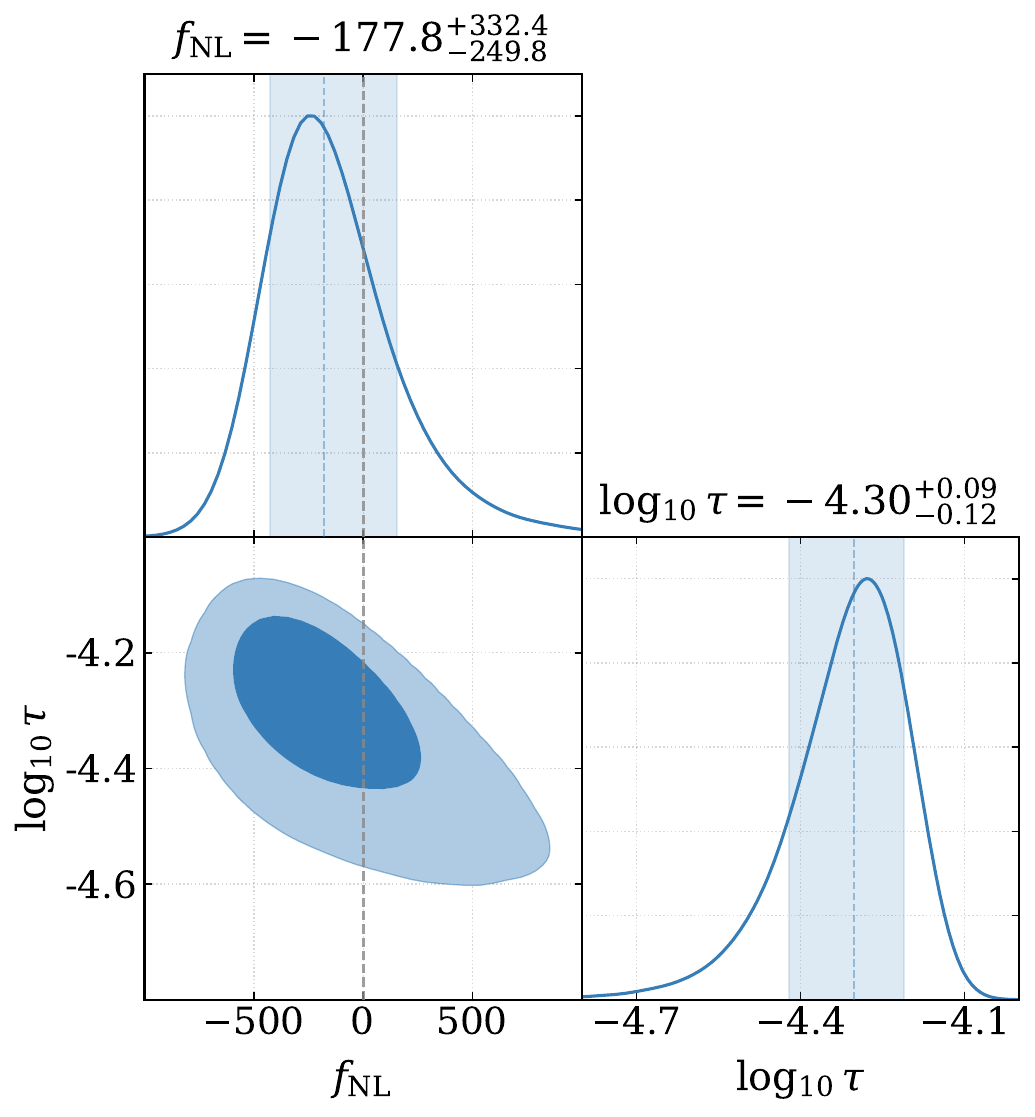}
\caption{\textbf{Posterior distribution from the kSZ power spectrum fit.} The constraints show the degeneracy between $\fnl$ and $\log\btau$.}
\label{fig:contour1}
\end{figure}
\begin{figure}[t!]
\centering
\includegraphics[width=\columnwidth]{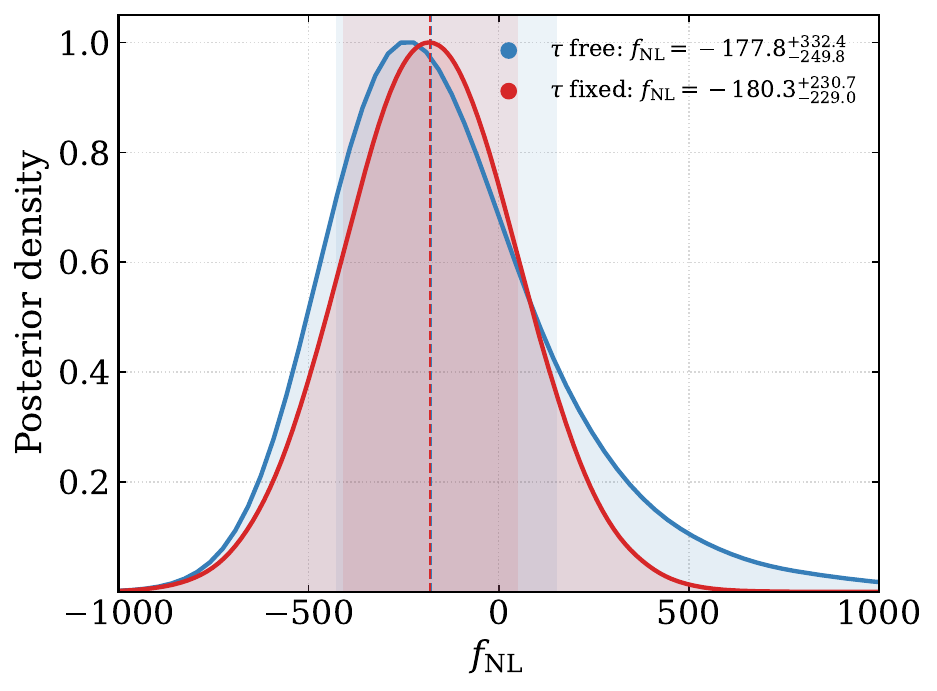}
\caption{\textbf{Effect of an external optical-depth constraint.} Posterior distributions of $\fnl$ obtained with $\btau$ free and with $\btau$ fixed to its best-fitting value.}
\label{fig:posterior}
\end{figure}
We fit the theoretical model to the measured $\hat{P}^{\ell=1}_{gk}$ using a Markov chain Monte Carlo (MCMC) analysis and constrain $\fnl$. The survey window function is properly convolved with the theoretical model to account for the survey geometry and the wide angle effect~\citep{Beutler2021}. The fitting range is chosen to be $k<0.05h/{\rm Mpc}$, ensuring that nonlinear bias terms are negligible. The cosmological parameters are fixed to the \textit{Planck18} results~\citep{PLANK2018}, and it leaves three degenerated free parameters: $b_1$, $\bar{\tau}$, and $\fnl$.

In appendix~\ref{app:b_1-Pgg}, $b_1$ is independently constrained using $\hat{P}^{\ell=0,2,4}_{gg}$. Its best-fitting value $b_1=2.0939$ will be adopted in the following $\fnl$ analysis and  $b_1$ will not be treated as a free parameter.

The measured kSZ dipole signal $\hpgk$ is shown in  Figure~\ref{fig:Pgk}. Over this $k$ range, its $\chi^2$ difference from a zero model is $35.9$. The best-fitting theoretical model (blue solid line) show generally good match with the data, especially the first two data points. Compared to the model with $\fnl=0$ (gray dashed line), $\hpgk$ at larger scales are more sensitive to the change of $\fnl$.This behaviour follows directly from the $\sim1/k^2$ scale dependence and highlights the potential of future larger-volume galaxy surveys for PNG constraints~\citep[e.g.,][]{ZhaoC2026}.

The posterior contour for the $\fnl-\log\bar{\tau}$ pair is shown in Figure~\ref{fig:contour1}. We see a  clear degeneracy between them. Meanwhile, since $\bar{\tau}$ is sensitive to all data points and $\fnl$ is most sensitive to the first several ones, the constraint on $\btau$ is considerably better than that of $\fnl$. 

This fact suggests that an external tight prior on $\btau$ could improve the PNG inference. This external information can come from X-ray~\citep{Flender2017}, tSZ~\citep{Battaglia2016}, FRB~\citep{Madhavacheril2019}, and Hydro-simulations~\citep{Soergel2018,Hadzhiyska2026}. We test this hypothesis by fixing $\btau$ to its best-fit value in Figure~\ref{fig:contour1} and refit the single parameter $\fnl$, with results shown in Figure~\ref{fig:posterior}. We do see that the $\fnl$ posterior is not only narrower, but also more Gaussian, compared to the free $\btau$ fitting, confirming the expected improvement.

\section{Conclusions and Discussions}
\label{sec:conclusion}

We have demonstrated, for the first time, the feasibility of inferring primordial non-Gaussianity from the galaxy density--kSZ cross-power spectrum. This observable is free from the velocity-reconstruction bias associated with kSZ velocity reconstruction and remains robust when the unknown galaxy optical depth is treated as a nuisance parameter. A tighter external prior on $\btau$ improves the $\fnl$ constraint. Further improvements are expected from advanced data sets such as DESI DR2 and the Simons Observatory, building on related kSZ analyses~\citep{Chaussidon2026,Hotinli2026}.

We also explored a joint analysis of $\hpgg$ and $\hpgk$ to constrain $b_1$ and $\fnl$ simultaneously. Given the relatively low signal-to-noise ratio of the kSZ measurement presented here, adding the kSZ signal provides only a marginal improvement and we do not show relevant results here. Nevertheless, higher-quality data should enable a joint analysis to yield tighter $\fnl$ constraints than either observable alone~\citep{Chaussidon2026,Hotinli2026}.

{\it Acknowledgments:} Y.Z. acknowledges the support from the National SKA Program of China (2025SKA0150100). X.O. acknowledges the supports from the National Natural Science Foundation of China (NSFC) under its Key Program (Grant No. 12533002) and General Program (Grant No. 12073088), National SKA Program of China No. 2020SKA0110402, and National key R\&D Program of China (Grant No. 2020YFC2201600).


\appendix

\section{The coupled optical depth bias}
\label{app:tau_bias}
\begin{figure}[t!]
\includegraphics[width=\columnwidth]{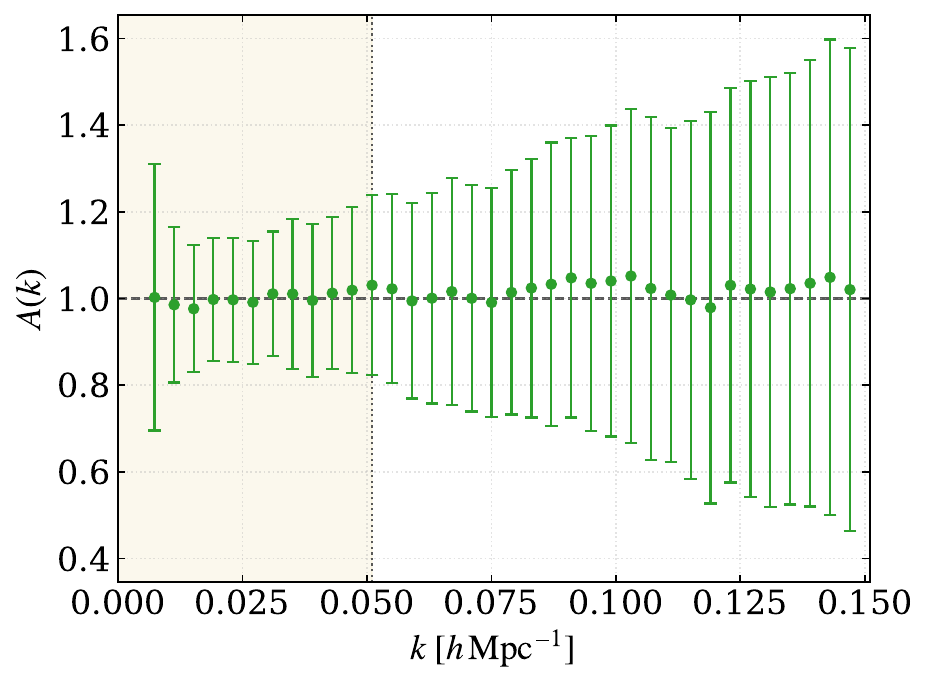}
\includegraphics[width=\columnwidth]{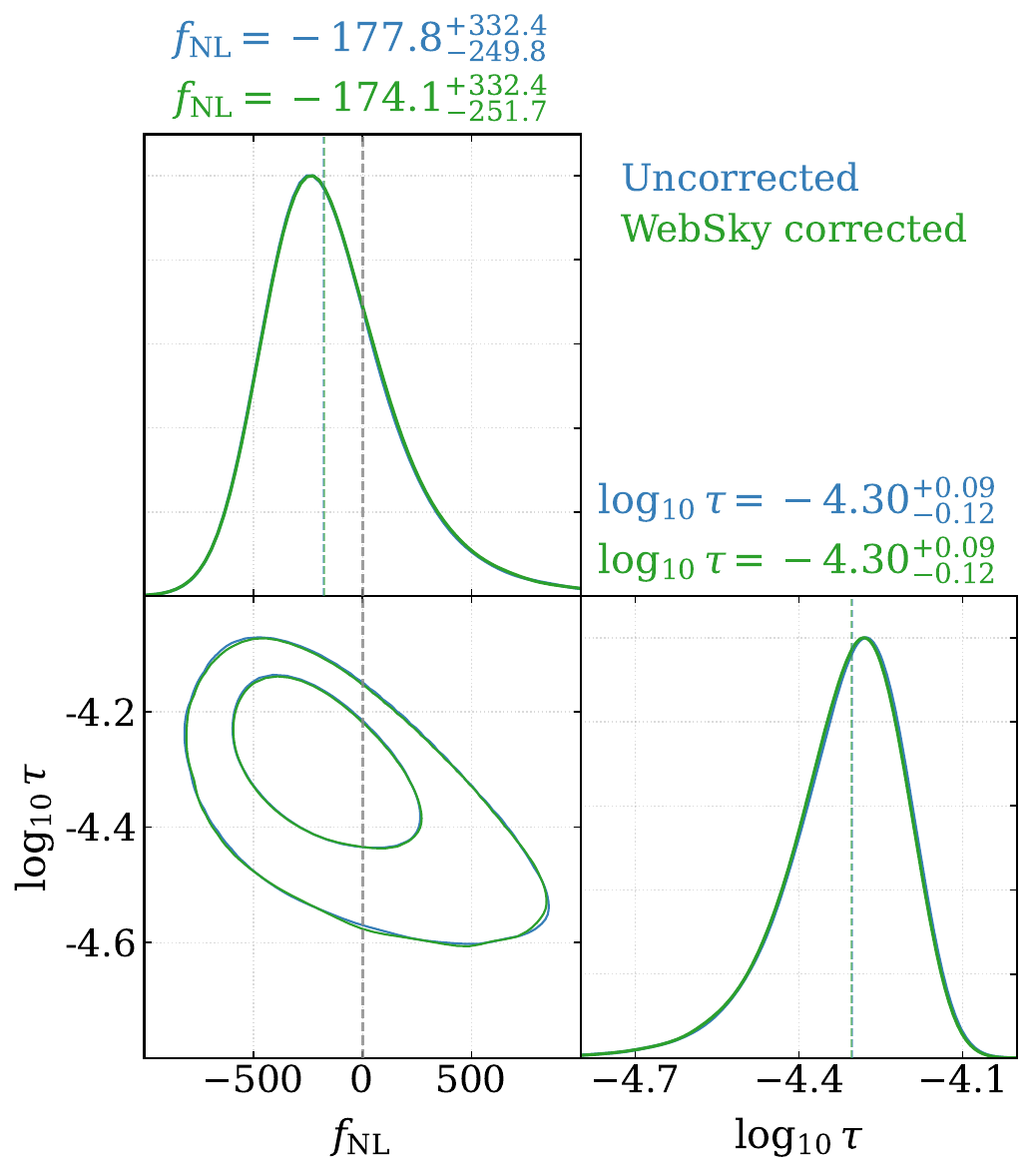}
\caption{\textbf{Test of the coupled optical-depth bias using WebSky.} Top: the normalized ratio $A(k)$, showing its scale dependence. The normalization uses data points at $k<0.05h$/Mpc. Bottom: the posterior obtained after correcting the theoretical $\pgk$ model with the measured $A(k)$.}
\label{fig:tau_bias}
\end{figure}
In this appendix, we use the Websky simulation to test the assumption behind equation~\ref{eq:Pgk}, that the optical depth of the galaxy sample can be regarded as a constant coefficient and will not introduce additional scale dependence to bias our $\fnl$ constraint through its coupling with the galaxy density field. 

To do this, we generate microwave map including only kSZ effect from the WebSky simulation to represent the kSZ signal of the ACT DR6 f150 map characteristics. The map is constructed at a HEALPix resolution of $N_{\rm side}=4096$, and is smoothed with a Gaussian beam of $\text{FWHM} = 1.42'$. The cosmological parameters adopted in the WebSky simulation follow the fiducial values described in~\cite{Stein2020}.

We measure $\hat{P}^{\ell}_{\rm kSZ}(k)$ and $\hat{P}^{\ell}_{gv}(k)$ from  WebSky. The latter is similar to the former, except that the $\delta T(\boldsymbol{s})$ in equation~\ref{eq:delta_T_k} is replaced by the radial peculiar velocity field. We then construct the normalized quantity
\begin{equation}
\label{eq:phi}
    A(k)=\frac{\hat{P}^{\ell}_{\rm kSZ}(k)}{\hat{P}^{\ell}_{gv}(k)}\Bigg/\left<\frac{\hat{P}^{\ell}_{\rm kSZ}(k)}{\hat{P}^{\ell}_{gv}(k)}\right>_{k_i}\,,
\end{equation}
which is normalized to unity to emphasize its scale dpendence. The galaxy mock sample is constructed by the halo occupation distribution (HOD) framework. The HOD parameters are fitted to the projected correlation function $w_p(r_p)$ of CMASS galaxies over transverse separations $r_p$ ranging from $0.5\ {\rm Mpc}/h$ to $80\ {\rm Mpc}/h$. Details of the fitting procedure will be presented in an updated version of~\cite{LiSH2026b}.

The result is shown in the left panel of Figure~\ref{fig:tau_bias}. We see that $A(k)$ is consistent with unity down to scales of $\sim0.15h/$Mpc, demonstrating that equation~\ref{eq:Pgk} holds and $\btau$ can be safely regarded as a constant in our analysis. We further correct theoretical model of $\pgk$ with the $A(k)$ measurement in Figure~\ref{fig:tau_bias}, and redo the fitting. The result is shown in the right panel of Figure~\ref{fig:tau_bias}. We see that the offset of $\fnl$ inference induced by $A(k)$ is negligible.

\section{$\MakeLowercase{b}_1$ constraint from the galaxy density power spectrum}
\label{app:b_1-Pgg}
\begin{figure}[t!]
\centering
\includegraphics[width=\columnwidth]{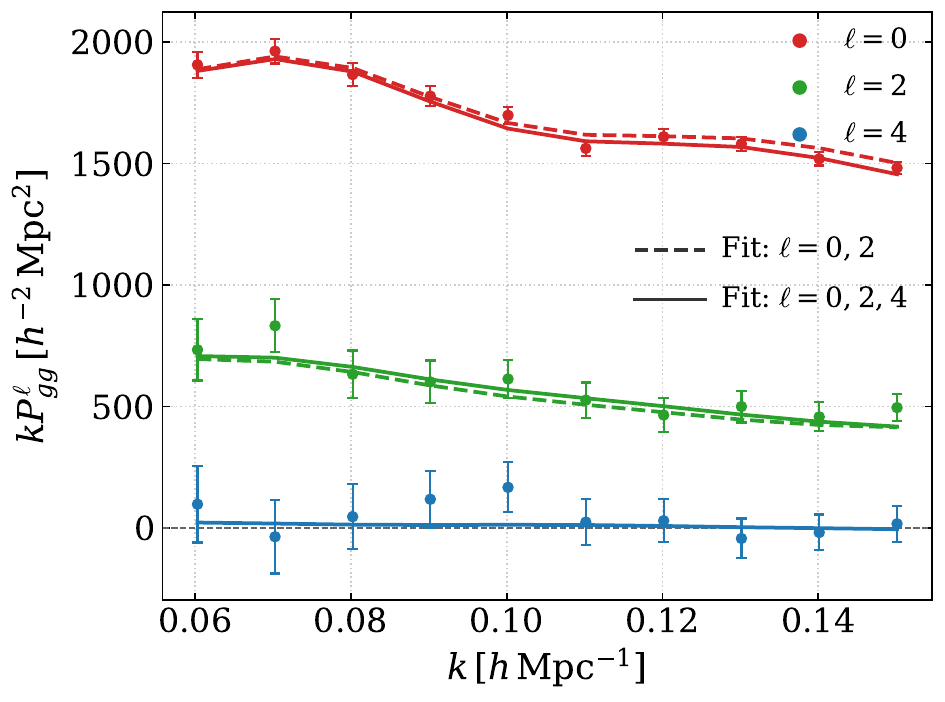}
\includegraphics[width=\columnwidth]{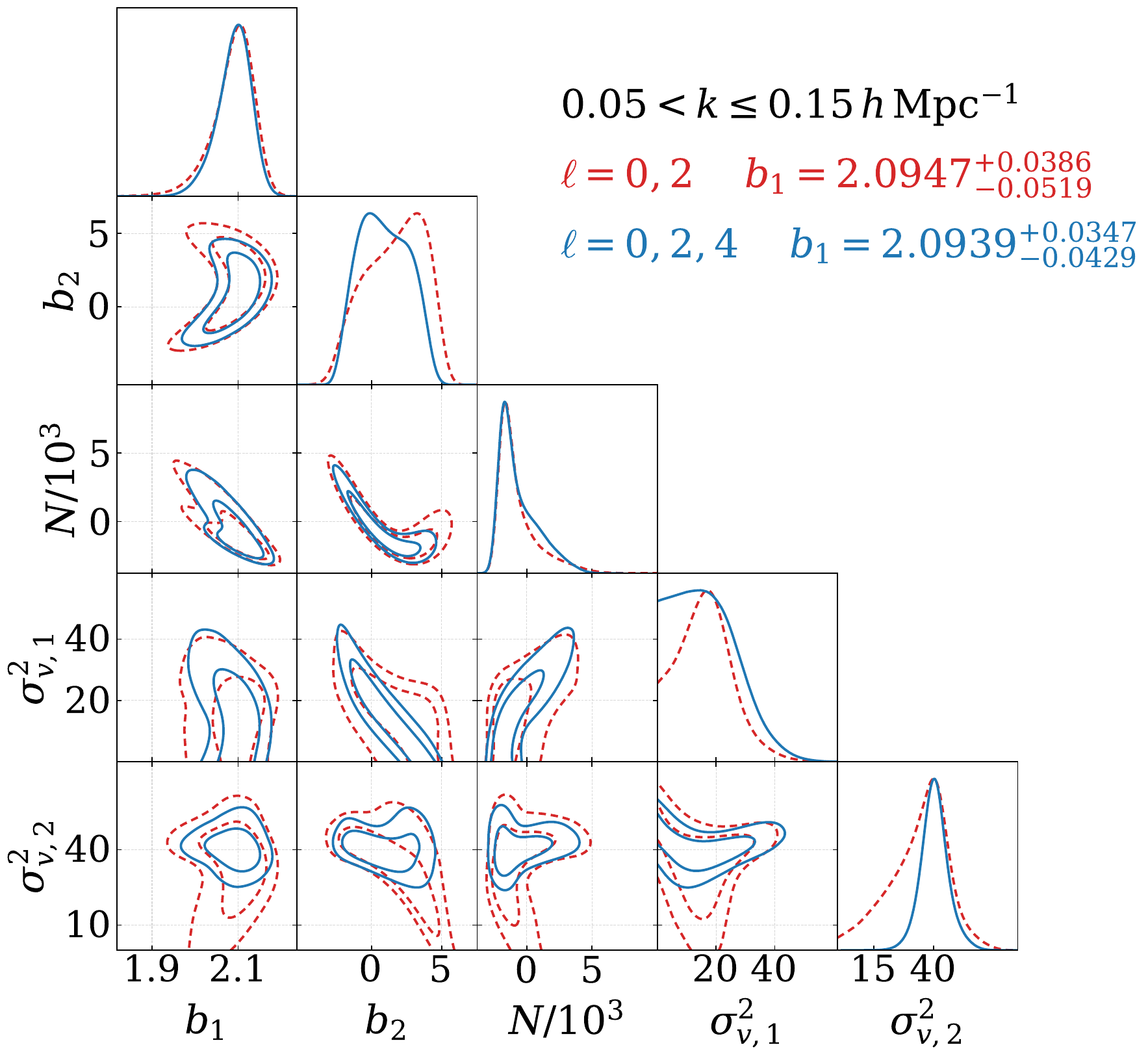}
\caption{\textbf{Linear bias measurement from the galaxy density power spectrum.} Top: measured galaxy power spectrum multipoles and the best-fitting theoretical model. Bottom: posterior constraints from the multipole fit.}
\label{fig:Pgg}
\end{figure}
The galaxy density multipoles $\hpgg$ over $0.05<k<0.15\,h\,{\rm Mpc}^{-1}$ are used to fit the linear bias $b_1$ while marginalizing over the remaining nuisance parameters. The fitting model is the nonlinear perturbation theory described in detail in Appendix H of Li and Zheng\citep{LiSH2026}. Its numerical implementation is publicly available at \url{https://github.com/shaohongli-code/theoretical_power_spectrum}.

The results are shown in Figure~\ref{fig:Pgg}. Adding the hexadecapole tightens the constraints of $\sigma_{v,1}^2$ and $\sigma_{v,2}^2$, while leaving $b_1$ constraint stable. We adopt $b_1=2.0939$, obtained from the $\ell=0,2,4$ fit, for the $\fnl$ analysis.

\bibliography{mybib}{}

@ARTICLE{Verde2000,
       author = {{Verde}, Licia and {Wang}, Limin and {Heavens}, Alan F. and {Kamionkowski}, Marc},
        title = "{Large-scale structure, the cosmic microwave background and primordial non-Gaussianity}",
      journal = {\mnras},
         year = 2000,
        month = mar,
       volume = {313},
       number = {1},
        pages = {141-147},
          doi = {10.1046/j.1365-8711.2000.03191.x},
archivePrefix = {arXiv},
       eprint = {astro-ph/9906301},
 primaryClass = {astro-ph},
       adsurl = {https://ui.adsabs.harvard.edu/abs/2000MNRAS.313..141V}
}

@ARTICLE{Maldacena2003,
       author = {{Maldacena}, Juan},
        title = "{Non-gaussian features of primordial fluctuations in single field inflationary models}",
      journal = {Journal of High Energy Physics},
         year = 2003,
        month = may,
       volume = {2003},
       number = {5},
          eid = {013},
        pages = {013},
          doi = {10.1088/1126-6708/2003/05/013},
archivePrefix = {arXiv},
       eprint = {astro-ph/0210603},
 primaryClass = {astro-ph},
       adsurl = {https://ui.adsabs.harvard.edu/abs/2003JHEP...05..013M}
}

@ARTICLE{Naess2025,
       author = {{Naess}, Sigurd and {Guan}, Yilun and {Duivenvoorden}, Adriaan J. and {Hasselfield}, Matthew and {Wang}, Yuhan and {Abril-Cabezas}, Irene and {Addison}, Graeme E. and {Ade}, Peter A.~R. and {Aiola}, Simone and {Alford}, Tommy and {Alonso}, David and {Amiri}, Mandana and {An}, Rui and {Atkins}, Zachary and {Austermann}, Jason E. and {Barbavara}, Eleonora and {Battaglia}, Nicholas and {Battistelli}, Elia Stefano and {Beall}, James A. and {Bean}, Rachel and {Beheshti}, Ali and {Beringue}, Benjamin and {Bhandarkar}, Tanay and {Biermann}, Emily and {Bolliet}, Boris and {Bond}, J Richard and {Calabrese}, Erminia and {Capalbo}, Valentina and {Carrero}, Felipe and {Chen}, Stephen and {Chesmore}, Grace and {Cho}, Hsiao-mei and {Choi}, Steve K. and {Clark}, Susan E. and {Cordova Rosado}, Rodrigo and {Cothard}, Nicholas F. and {Coughlin}, Kevin and {Coulton}, William and {Crichton}, Devin and {Crowley}, Kevin T. and {Devlin}, Mark J. and {Dicker}, Simon and {Duell}, Cody J. and {Duff}, Shannon M. and {Dunkley}, Jo and {Dunner}, Rolando and {Embil Villagra}, Carmen and {Fankhanel}, Max and {Farren}, Gerrit S. and {Ferraro}, Simone and {Foster}, Allen and {Freundt}, Rodrigo and {Fuzia}, Brittany and {Gallardo}, Patricio A. and {Garrido}, Xavier and {Giardiello}, Serena and {Gill}, Ajay and {Givans}, Jahmour and {Gluscevic}, Vera and {Golec}, Joseph E. and {Gong}, Yulin and {Halpern}, Mark and {Harrison}, Ian and {Healy}, Erin and {Henderson}, Shawn and {Hensley}, Brandon and {Herv{\'\i}as-Caimapo}, Carlos and {Hill}, J. Colin and {Hilton}, Gene C. and {Hilton}, Matt and {Hincks}, Adam D. and {Hlo{\v{z}}ek}, Ren{\'e}e and {Ho}, Shuay-Pwu Patty and {Hood}, John and {Hornecker}, Erika and {Huber}, Zachary B. and {Hubmayr}, Johannes and {Huffenberger}, Kevin M. and {Hughes}, John P. and {Ikape}, Margaret and {Irwin}, Kent and {Isopi}, Giovanni and {Jense}, Hidde T. and {Joshi}, Neha and {Keller}, Ben and {Kim}, Joshua and {Knowles}, Kenda and {Koopman}, Brian J. and {Kosowsky}, Arthur and {Kramer}, Darby and {Kusiak}, Aleksandra and {La Posta}, Adrien and {Lagu{\"e}}, Alex and {Lakey}, Victoria and {Lee}, Eunseong and {Li}, Yaqiong and {Li}, Zack and {Limon}, Michele and {Lokken}, Martine and {Louis}, Thibaut and {Lungu}, Marius and {MacCrann}, Niall and {MacInnis}, Amanda and {Madhavacheril}, Mathew S. and {Maldonado}, Diego and {Maldonado}, Felipe and {Mallaby-Kay}, Maya and {Marques}, Gabriela A. and {van Marrewijk}, Joshiwa and {McCarthy}, Fiona and {McMahon}, Jeff and {Mehta}, Yogesh and {Menanteau}, Felipe and {Moodley}, Kavilan and {Morris}, Thomas W. and {Mroczkowski}, Tony and {Namikawa}, Toshiya and {Nati}, Federico and {Nerval}, Simran K. and {Newburgh}, Laura and {Nicola}, Andrina and {Niemack}, Michael D. and {Nolta}, Michael R. and {Orlowski-Scherer}, John and {Page}, Lyman A. and {Pandey}, Shivam and {Partridge}, Bruce and {Perez Sarmiento}, Karen and {Prince}, Heather and {Puddu}, Roberto and {Qu}, Frank J. and {Quiroga}, Rodrigo and {Ragavan}, Damien C. and {Ried Guachalla}, Bernardita and {Rogers}, Keir K. and {Rojas}, Felipe and {Sakuma}, Tai and {Schaan}, Emmanuel and {Schmitt}, Benjamin L. and {Sehgal}, Neelima and {Shaikh}, Shabbir and {Sherwin}, Blake D. and {Sierra}, Carlos and {Sievers}, Jon and {Sif{\'o}n}, Crist{\'o}bal and {Simon}, Sara and {Sonka}, Rita and {Spergel}, David N. and {Staggs}, Suzanne T. and {Storer}, Emilie and {Surrao}, Kristen and {Switzer}, Eric R. and {Tampier}, Niklas and {Thornton}, Robert and {Trac}, Hy and {Tucker}, Carole and {Ullom}, Joel and {Vale}, Leila R. and {Van Engelen}, Alexander and {Van Lanen}, Jeff and {Vargas}, Cristian and {Vavagiakis}, Eve M. and {Wagoner}, Kasey and {Wenzl}, Lukas and {Wollack}, Edward J. and {Zheng}, Kaiwen},
        title = "{The Atacama Cosmology Telescope: DR6 Maps}",
      journal = {arXiv e-prints},
         year = 2025,
        month = mar,
          eid = {arXiv:2503.14451},
        pages = {arXiv:2503.14451},
          doi = {10.48550/arXiv.2503.14451},
archivePrefix = {arXiv},
       eprint = {2503.14451},
 primaryClass = {astro-ph.CO},
       adsurl = {https://ui.adsabs.harvard.edu/abs/2025arXiv250314451N}
}

@ARTICLE{Stein2020,
       author = {{Stein}, George and {Alvarez}, Marcelo A. and {Bond}, J. Richard and {van Engelen}, Alexander and {Battaglia}, Nicholas},
        title = "{The Websky extragalactic CMB simulations}",
      journal = {\jcap},
         year = 2020,
        month = oct,
       volume = {2020},
       number = {10},
          eid = {012},
        pages = {012},
          doi = {10.1088/1475-7516/2020/10/012},
archivePrefix = {arXiv},
       eprint = {2001.08787},
 primaryClass = {astro-ph.CO},
       adsurl = {https://ui.adsabs.harvard.edu/abs/2020JCAP...10..012S}
}

@ARTICLE{Li2024,
       author = {{Li}, Shaohong and {Zheng}, Yi and {Chen}, Ziyang and {Xu}, Haojie and {Yang}, Xiaohu},
        title = "{Detection of Pairwise Kinetic Sunyaev{\textendash}Zel'dovich Effect with DESI Galaxy Groups and Planck in Fourier Space}",
      journal = {\apjs},
         year = 2024,
        month = mar,
       volume = {271},
       number = {1},
          eid = {30},
        pages = {30},
          doi = {10.3847/1538-4365/ad1bd8},
archivePrefix = {arXiv},
       eprint = {2401.03507},
 primaryClass = {astro-ph.CO},
       adsurl = {https://ui.adsabs.harvard.edu/abs/2024ApJS..271...30L}
}

@ARTICLE{Beutler2021,
       author = {{Beutler}, Florian and {McDonald}, Patrick},
        title = "{Unified galaxy power spectrum measurements from 6dFGS, BOSS, and eBOSS}",
      journal = {\jcap},
         year = 2021,
        month = nov,
       volume = {2021},
       number = {11},
          eid = {031},
        pages = {031},
          doi = {10.1088/1475-7516/2021/11/031},
archivePrefix = {arXiv},
       eprint = {2106.06324},
 primaryClass = {astro-ph.CO},
       adsurl = {https://ui.adsabs.harvard.edu/abs/2021JCAP...11..031B}
}

@ARTICLE{Feldman1994,
       author = {{Feldman}, Hume A. and {Kaiser}, Nick and {Peacock}, John A.},
        title = "{Power-Spectrum Analysis of Three-dimensional Redshift Surveys}",
      journal = {\apj},
         year = 1994,
        month = may,
       volume = {426},
        pages = {23},
          doi = {10.1086/174036},
archivePrefix = {arXiv},
       eprint = {astro-ph/9304022},
 primaryClass = {astro-ph},
       adsurl = {https://ui.adsabs.harvard.edu/abs/1994ApJ...426...23F},
}

@ARTICLE{Beutler2017,
       author = {{Beutler}, Florian and {Seo}, Hee-Jong and {Saito}, Shun and {Chuang}, Chia-Hsun and {Cuesta}, Antonio J. and {Eisenstein}, Daniel J. and {Gil-Mar{\'\i}n}, H{\'e}ctor and {Grieb}, Jan Niklas and {Hand}, Nick and {Kitaura}, Francisco-Shu and {Modi}, Chirag and {Nichol}, Robert C. and {Olmstead}, Matthew D. and {Percival}, Will J. and {Prada}, Francisco and {S{\'a}nchez}, Ariel G. and {Rodriguez-Torres}, Sergio and {Ross}, Ashley J. and {Ross}, Nicholas P. and {Schneider}, Donald P. and {Tinker}, Jeremy and {Tojeiro}, Rita and {Vargas-Maga{\~n}a}, Mariana},
        title = "{The clustering of galaxies in the completed SDSS-III Baryon Oscillation Spectroscopic Survey: anisotropic galaxy clustering in Fourier space}",
      journal = {\mnras},
         year = 2017,
        month = apr,
       volume = {466},
       number = {2},
        pages = {2242-2260},
          doi = {10.1093/mnras/stw3298},
archivePrefix = {arXiv},
       eprint = {1607.03150},
 primaryClass = {astro-ph.CO},
       adsurl = {https://ui.adsabs.harvard.edu/abs/2017MNRAS.466.2242B}
}

@ARTICLE{Chen2022,
       author = {{Chen}, Ziyang and {Zhang}, Pengjie and {Yang}, Xiaohu and {Zheng}, Yi},
        title = "{Detection of pairwise kSZ effect with DESI galaxy clusters and Planck}",
      journal = {\mnras},
         year = 2022,
        month = mar,
       volume = {510},
       number = {4},
        pages = {5916-5928},
          doi = {10.1093/mnras/stab3604},
archivePrefix = {arXiv},
       eprint = {2109.04092},
 primaryClass = {astro-ph.CO},
       adsurl = {https://ui.adsabs.harvard.edu/abs/2022MNRAS.510.5916C}
}

@ARTICLE{Yamamoto05,
   author = {{Yamamoto}, K. and {Bassett}, B.~A. and {Nishioka}, H.},
    title = "{Dark Energy Reflections in the Redshift-Space Quadrupole}",
  journal = {Physical Review Letters},
   eprint = {arXiv:astro-ph/0409207},
     year = 2005,
    month = feb,
   volume = 94,
   number = 5,
      eid = {051301},
    pages = {051301},
      doi = {10.1103/PhysRevLett.94.051301},
   adsurl = {http://adsabs.harvard.edu/abs/2005PhRvL..94e1301Y}
}

@ARTICLE{Sugiyama2018,
       author = {{Sugiyama}, Naonori S. and {Okumura}, Teppei and {Spergel}, David N.},
        title = "{A direct measure of free electron gas via the kinematic Sunyaev-Zel'dovich effect in Fourier-space analysis}",
      journal = {\mnras},
         year = "2018",
        month = "Apr",
       volume = {475},
       number = {3},
        pages = {3764-3785},
          doi = {10.1093/mnras/stx3362},
archivePrefix = {arXiv},
       eprint = {1705.07449},
 primaryClass = {astro-ph.CO},
       adsurl = {https://ui.adsabs.harvard.edu/abs/2018MNRAS.475.3764S}
}

@ARTICLE{PLANK2018,
       author = {{Planck Collaboration} and {Aghanim}, N. and {Akrami}, Y. and {Ashdown}, M. and {Aumont}, J. and {Baccigalupi}, C. and {Ballardini}, M. and {Banday}, A.~J. and {Barreiro}, R.~B. and {Bartolo}, N. and {Basak}, S. and {Battye}, R. and {Benabed}, K. and {Bernard}, J.-P. and {Bersanelli}, M. and {Bielewicz}, P. and {Bock}, J.~J. and {Bond}, J.~R. and {Borrill}, J. and {Bouchet}, F.~R. and {Boulanger}, F. and {Bucher}, M. and {Burigana}, C. and {Butler}, R.~C. and {Calabrese}, E. and {Cardoso}, J.-F. and {Carron}, J. and {Challinor}, A. and {Chiang}, H.~C. and {Chluba}, J. and {Colombo}, L.~P.~L. and {Combet}, C. and {Contreras}, D. and {Crill}, B.~P. and {Cuttaia}, F. and {de Bernardis}, P. and {de Zotti}, G. and {Delabrouille}, J. and {Delouis}, J.-M. and {Di Valentino}, E. and {Diego}, J.~M. and {Dor{\'e}}, O. and {Douspis}, M. and {Ducout}, A. and {Dupac}, X. and {Dusini}, S. and {Efstathiou}, G. and {Elsner}, F. and {En{\ss}lin}, T.~A. and {Eriksen}, H.~K. and {Fantaye}, Y. and {Farhang}, M. and {Fergusson}, J. and {Fernandez-Cobos}, R. and {Finelli}, F. and {Forastieri}, F. and {Frailis}, M. and {Fraisse}, A.~A. and {Franceschi}, E. and {Frolov}, A. and {Galeotta}, S. and {Galli}, S. and {Ganga}, K. and {G{\'e}nova-Santos}, R.~T. and {Gerbino}, M. and {Ghosh}, T. and {Gonz{\'a}lez-Nuevo}, J. and {G{\'o}rski}, K.~M. and {Gratton}, S. and {Gruppuso}, A. and {Gudmundsson}, J.~E. and {Hamann}, J. and {Handley}, W. and {Hansen}, F.~K. and {Herranz}, D. and {Hildebrandt}, S.~R. and {Hivon}, E. and {Huang}, Z. and {Jaffe}, A.~H. and {Jones}, W.~C. and {Karakci}, A. and {Keih{\"a}nen}, E. and {Keskitalo}, R. and {Kiiveri}, K. and {Kim}, J. and {Kisner}, T.~S. and {Knox}, L. and {Krachmalnicoff}, N. and {Kunz}, M. and {Kurki-Suonio}, H. and {Lagache}, G. and {Lamarre}, J.-M. and {Lasenby}, A. and {Lattanzi}, M. and {Lawrence}, C.~R. and {Le Jeune}, M. and {Lemos}, P. and {Lesgourgues}, J. and {Levrier}, F. and {Lewis}, A. and {Liguori}, M. and {Lilje}, P.~B. and {Lilley}, M. and {Lindholm}, V. and {L{\'o}pez-Caniego}, M. and {Lubin}, P.~M. and {Ma}, Y.-Z. and {Mac{\'\i}as-P{\'e}rez}, J.~F. and {Maggio}, G. and {Maino}, D. and {Mandolesi}, N. and {Mangilli}, A. and {Marcos-Caballero}, A. and {Maris}, M. and {Martin}, P.~G. and {Martinelli}, M. and {Mart{\'\i}nez-Gonz{\'a}lez}, E. and {Matarrese}, S. and {Mauri}, N. and {McEwen}, J.~D. and {Meinhold}, P.~R. and {Melchiorri}, A. and {Mennella}, A. and {Migliaccio}, M. and {Millea}, M. and {Mitra}, S. and {Miville-Desch{\^e}nes}, M.-A. and {Molinari}, D. and {Montier}, L. and {Morgante}, G. and {Moss}, A. and {Natoli}, P. and {N{\o}rgaard-Nielsen}, H.~U. and {Pagano}, L. and {Paoletti}, D. and {Partridge}, B. and {Patanchon}, G. and {Peiris}, H.~V. and {Perrotta}, F. and {Pettorino}, V. and {Piacentini}, F. and {Polastri}, L. and {Polenta}, G. and {Puget}, J.-L. and {Rachen}, J.~P. and {Reinecke}, M. and {Remazeilles}, M. and {Renzi}, A. and {Rocha}, G. and {Rosset}, C. and {Roudier}, G. and {Rubi{\~n}o-Mart{\'\i}n}, J.~A. and {Ruiz-Granados}, B. and {Salvati}, L. and {Sandri}, M. and {Savelainen}, M. and {Scott}, D. and {Shellard}, E.~P.~S. and {Sirignano}, C. and {Sirri}, G. and {Spencer}, L.~D. and {Sunyaev}, R. and {Suur-Uski}, A.-S. and {Tauber}, J.~A. and {Tavagnacco}, D. and {Tenti}, M. and {Toffolatti}, L. and {Tomasi}, M. and {Trombetti}, T. and {Valenziano}, L. and {Valiviita}, J. and {Van Tent}, B. and {Vibert}, L. and {Vielva}, P. and {Villa}, F. and {Vittorio}, N. and {Wandelt}, B.~D. and {Wehus}, I.~K. and {White}, M. and {White}, S.~D.~M. and {Zacchei}, A. and {Zonca}, A.},
        title = "{Planck 2018 results. VI. Cosmological parameters}",
      journal = {\aap},
         year = 2020,
        month = sep,
       volume = {641},
          eid = {A6},
        pages = {A6},
          doi = {10.1051/0004-6361/201833910},
archivePrefix = {arXiv},
       eprint = {1807.06209},
 primaryClass = {astro-ph.CO},
       adsurl = {https://ui.adsabs.harvard.edu/abs/2020A&A...641A...6P}
}

@ARTICLE{kSZ1970,
       author = {{Sunyaev}, R.~A. and {Zeldovich}, Ya. B.},
        title = "{Small-Scale Fluctuations of Relic Radiation}",
      journal = {\apss},
         year = "1970",
        month = "Apr",
       volume = {7},
       number = {1},
        pages = {3-19},
          doi = {10.1007/BF00653471},
       adsurl = {https://ui.adsabs.harvard.edu/abs/1970Ap&SS...7....3S}
}

@ARTICLE{kSZ1972,
       author = {{Sunyaev}, R.~A. and {Zeldovich}, Ya. B.},
        title = "{The Observations of Relic Radiation as a Test of the Nature of X-Ray Radiation from the Clusters of Galaxies}",
      journal = {Comments on Astrophysics and Space Physics},
         year = "1972",
        month = "Nov",
       volume = {4},
        pages = {173},
       adsurl = {https://ui.adsabs.harvard.edu/abs/1972CoASP...4..173S}
}

@ARTICLE{kSZ1980,
       author = {{Sunyaev}, R.~A. and {Zeldovich}, Ia. B.},
        title = "{The velocity of clusters of galaxies relative to the microwave background - The possibility of its measurement.}",
      journal = {\mnras},
         year = "1980",
        month = "Feb",
       volume = {190},
        pages = {413-420},
          doi = {10.1093/mnras/190.3.413},
       adsurl = {https://ui.adsabs.harvard.edu/abs/1980MNRAS.190..413S}
}

@ARTICLE{Seljak2009,
       author = {{Seljak}, Uro{\v{s}}},
        title = "{Extracting Primordial Non-Gaussianity without Cosmic Variance}",
      journal = {\prl},
         year = 2009,
        month = jan,
       volume = {102},
       number = {2},
          eid = {021302},
        pages = {021302},
          doi = {10.1103/PhysRevLett.102.021302},
archivePrefix = {arXiv},
       eprint = {0807.1770},
 primaryClass = {astro-ph},
       adsurl = {https://ui.adsabs.harvard.edu/abs/2009PhRvL.102b1302S}
}

@ARTICLE{Battaglia2016,
       author = {{Battaglia}, N.},
        title = "{The tau of galaxy clusters}",
      journal = {\jcap},
         year = 2016,
        month = aug,
       volume = {2016},
       number = {8},
          eid = {058},
        pages = {058},
          doi = {10.1088/1475-7516/2016/08/058},
archivePrefix = {arXiv},
       eprint = {1607.02442},
 primaryClass = {astro-ph.CO},
       adsurl = {https://ui.adsabs.harvard.edu/abs/2016JCAP...08..058B}
}

@ARTICLE{Reid2016,
       author = {{Reid}, Beth and {Ho}, Shirley and {Padmanabhan}, Nikhil and {Percival}, Will J. and {Tinker}, Jeremy and {Tojeiro}, Rita and {White}, Martin and {Eisenstein}, Daniel J. and {Maraston}, Claudia and {Ross}, Ashley J. and {S{\'a}nchez}, Ariel G. and {Schlegel}, David and {Sheldon}, Erin and {Strauss}, Michael A. and {Thomas}, Daniel and {Wake}, David and {Beutler}, Florian and {Bizyaev}, Dmitry and {Bolton}, Adam S. and {Brownstein}, Joel R. and {Chuang}, Chia-Hsun and {Dawson}, Kyle and {Harding}, Paul and {Kitaura}, Francisco-Shu and {Leauthaud}, Alexie and {Masters}, Karen and {McBride}, Cameron K. and {More}, Surhud and {Olmstead}, Matthew D. and {Oravetz}, Daniel and {Nuza}, Sebasti{\'a}n E. and {Pan}, Kaike and {Parejko}, John and {Pforr}, Janine and {Prada}, Francisco and {Rodr{\'\i}guez-Torres}, Sergio and {Salazar-Albornoz}, Salvador and {Samushia}, Lado and {Schneider}, Donald P. and {Sc{\'o}ccola}, Claudia G. and {Simmons}, Audrey and {Vargas-Magana}, Mariana},
        title = "{SDSS-III Baryon Oscillation Spectroscopic Survey Data Release 12: galaxy target selection and large-scale structure catalogues}",
      journal = {\mnras},
         year = 2016,
        month = jan,
       volume = {455},
       number = {2},
        pages = {1553-1573},
          doi = {10.1093/mnras/stv2382},
archivePrefix = {arXiv},
       eprint = {1509.06529},
 primaryClass = {astro-ph.CO},
       adsurl = {https://ui.adsabs.harvard.edu/abs/2016MNRAS.455.1553R}
}

@ARTICLE{Ade2016,
       author = {{Planck Collaboration} and {Ade}, P.~A.~R. and {Aghanim}, N. and {Arnaud}, M. and {Arroja}, F. and {Ashdown}, M. and {Aumont}, J. and {Baccigalupi}, C. and {Ballardini}, M. and {Banday}, A.~J. and {Barreiro}, R.~B. and {Bartolo}, N. and {Basak}, S. and {Battaner}, E. and {Benabed}, K. and {Beno{\^\i}t}, A. and {Benoit-L{\'e}vy}, A. and {Bernard}, J.-P. and {Bersanelli}, M. and {Bielewicz}, P. and {Bock}, J.~J. and {Bonaldi}, A. and {Bonavera}, L. and {Bond}, J.~R. and {Borrill}, J. and {Bouchet}, F.~R. and {Boulanger}, F. and {Bucher}, M. and {Burigana}, C. and {Butler}, R.~C. and {Calabrese}, E. and {Cardoso}, J.-F. and {Catalano}, A. and {Challinor}, A. and {Chamballu}, A. and {Chiang}, H.~C. and {Christensen}, P.~R. and {Church}, S. and {Clements}, D.~L. and {Colombi}, S. and {Colombo}, L.~P.~L. and {Combet}, C. and {Couchot}, F. and {Coulais}, A. and {Crill}, B.~P. and {Curto}, A. and {Cuttaia}, F. and {Danese}, L. and {Davies}, R.~D. and {Davis}, R.~J. and {de Bernardis}, P. and {de Rosa}, A. and {de Zotti}, G. and {Delabrouille}, J. and {D{\'e}sert}, F.-X. and {Diego}, J.~M. and {Dole}, H. and {Donzelli}, S. and {Dor{\'e}}, O. and {Douspis}, M. and {Ducout}, A. and {Dupac}, X. and {Efstathiou}, G. and {Elsner}, F. and {En{\ss}lin}, T.~A. and {Eriksen}, H.~K. and {Fergusson}, J. and {Finelli}, F. and {Forni}, O. and {Frailis}, M. and {Fraisse}, A.~A. and {Franceschi}, E. and {Frejsel}, A. and {Galeotta}, S. and {Galli}, S. and {Ganga}, K. and {Gauthier}, C. and {Ghosh}, T. and {Giard}, M. and {Giraud-H{\'e}raud}, Y. and {Gjerl{\o}w}, E. and {Gonz{\'a}lez-Nuevo}, J. and {G{\'o}rski}, K.~M. and {Gratton}, S. and {Gregorio}, A. and {Gruppuso}, A. and {Gudmundsson}, J.~E. and {Hamann}, J. and {Hansen}, F.~K. and {Hanson}, D. and {Harrison}, D.~L. and {Heavens}, A. and {Helou}, G. and {Henrot-Versill{\'e}}, S. and {Hern{\'a}ndez-Monteagudo}, C. and {Herranz}, D. and {Hildebrandt}, S.~R. and {Hivon}, E. and {Hobson}, M. and {Holmes}, W.~A. and {Hornstrup}, A. and {Hovest}, W. and {Huang}, Z. and {Huffenberger}, K.~M. and {Hurier}, G. and {Jaffe}, A.~H. and {Jaffe}, T.~R. and {Jones}, W.~C. and {Juvela}, M. and {Keih{\"a}nen}, E. and {Keskitalo}, R. and {Kim}, J. and {Kisner}, T.~S. and {Knoche}, J. and {Kunz}, M. and {Kurki-Suonio}, H. and {Lacasa}, F. and {Lagache}, G. and {L{\"a}hteenm{\"a}ki}, A. and {Lamarre}, J.-M. and {Lasenby}, A. and {Lattanzi}, M. and {Lawrence}, C.~R. and {Leonardi}, R. and {Lesgourgues}, J. and {Levrier}, F. and {Lewis}, A. and {Liguori}, M. and {Lilje}, P.~B. and {Linden-V{\o}rnle}, M. and {L{\'o}pez-Caniego}, M. and {Lubin}, P.~M. and {Mac{\'\i}as-P{\'e}rez}, J.~F. and {Maggio}, G. and {Maino}, D. and {Mandolesi}, N. and {Mangilli}, A. and {Marinucci}, D. and {Maris}, M. and {Martin}, P.~G. and {Mart{\'\i}nez-Gonz{\'a}lez}, E. and {Masi}, S. and {Matarrese}, S. and {McGehee}, P. and {Meinhold}, P.~R. and {Melchiorri}, A. and {Mendes}, L. and {Mennella}, A. and {Migliaccio}, M. and {Mitra}, S. and {Miville-Desch{\^e}nes}, M.-A. and {Moneti}, A. and {Montier}, L. and {Morgante}, G. and {Mortlock}, D. and {Moss}, A. and {M{\"u}nchmeyer}, M. and {Munshi}, D. and {Murphy}, J.~A. and {Naselsky}, P. and {Nati}, F. and {Natoli}, P. and {Netterfield}, C.~B. and {N{\o}rgaard-Nielsen}, H.~U. and {Noviello}, F. and {Novikov}, D. and {Novikov}, I. and {Oxborrow}, C.~A. and {Paci}, F. and {Pagano}, L. and {Pajot}, F. and {Paoletti}, D. and {Pasian}, F. and {Patanchon}, G. and {Peiris}, H.~V. and {Perdereau}, O. and {Perotto}, L. and {Perrotta}, F. and {Pettorino}, V. and {Piacentini}, F. and {Piat}, M. and {Pierpaoli}, E. and {Pietrobon}, D. and {Plaszczynski}, S. and {Pointecouteau}, E. and {Polenta}, G. and {Popa}, L. and {Pratt}, G.~W. and {Pr{\'e}zeau}, G. and {Prunet}, S. and {Puget}, J.-L. and {Rachen}, J.~P. and {Racine}, B. and {Rebolo}, R. and {Reinecke}, M. and {Remazeilles}, M. and {Renault}, C. and {Renzi}, A. and {Ristorcelli}, I. and {Rocha}, G.},
        title = "{Planck 2015 results. XVII. Constraints on primordial non-Gaussianity}",
      journal = {\aap},
         year = 2016,
        month = sep,
       volume = {594},
          eid = {A17},
        pages = {A17},
          doi = {10.1051/0004-6361/201525836},
archivePrefix = {arXiv},
       eprint = {1502.01592},
 primaryClass = {astro-ph.CO},
       adsurl = {https://ui.adsabs.harvard.edu/abs/2016A&A...594A..17P}
}

@ARTICLE{Komatsu2001,
       author = {{Komatsu}, Eiichiro and {Spergel}, David N.},
        title = "{Acoustic signatures in the primary microwave background bispectrum}",
      journal = {\prd},
         year = 2001,
        month = mar,
       volume = {63},
       number = {6},
          eid = {063002},
        pages = {063002},
          doi = {10.1103/PhysRevD.63.063002},
archivePrefix = {arXiv},
       eprint = {astro-ph/0005036},
 primaryClass = {astro-ph},
       adsurl = {https://ui.adsabs.harvard.edu/abs/2001PhRvD..63f3002K}
}

@ARTICLE{Dalal2008,
       author = {{Dalal}, Neal and {Dor{\'e}}, Olivier and {Huterer}, Dragan and {Shirokov}, Alexander},
        title = "{Imprints of primordial non-Gaussianities on large-scale structure: Scale-dependent bias and abundance of virialized objects}",
      journal = {\prd},
         year = 2008,
        month = jun,
       volume = {77},
       number = {12},
          eid = {123514},
        pages = {123514},
          doi = {10.1103/PhysRevD.77.123514},
archivePrefix = {arXiv},
       eprint = {0710.4560},
 primaryClass = {astro-ph},
       adsurl = {https://ui.adsabs.harvard.edu/abs/2008PhRvD..77l3514D}
}
\bibliographystyle{aasjournal}
\end{document}